# Voltage-Only Tic-Toc Switching: Micromagnetic Simulations of a Dual-Free-Layer SAF-MTJ

Lujie Liao, Xianzhuo Zhao, Hao Wang, *Member, IEEE*, Sheng Chang, *Senior Member*, *IEEE*

***Abstract*— High write-current densities in conventional current-driven magnetic random-access memory (MRAM) can lead to significant Joule heating and raise device-reliability concerns. These limitations motivate voltage-driven switching approaches for high-density, low-power, nonvolatile memory. In this letter, we investigate voltage-only Tic-Toc switching through micromagnetic simulations of a perpendicular magnetic tunnel junction with a dual-free-layer synthetic antiferromagnet (SAF-MTJ). The switching scheme combines voltage-controlled magnetic anisotropy (VCMA) and voltage-controlled exchange coupling (VCEC) to induce sequential reversal of the two free layers under a bipolar voltage pulse sequence. These pulses jointly modulate the perpendicular magnetic anisotropy (PMA) of the first free layer (FL1) and the interlayer exchange coupling (IEC) between FL1 and the second free layer (FL2). Our findings indicate that cooperative VCMA and VCEC enable sequential switching without applied magnetic fields or spin-polarized write currents, offering a promising approach to nonvolatile SAF-MTJ memory design.**

## I. INTRODUCTION

MAGNETIC tunnel junctions (MTJs), the core storage elements of magnetic random-access memory (MRAM), encode binary information in resistance states determined by the relative magnetization orientations of the free and reference layers. Compatibility with complementary metal-oxide-semiconductor (CMOS) processing makes them promising candidates for embedded memory and integrated memory-computing systems [1]. Conventional writing schemes primarily rely on current-induced spin-transfer torque (STT) or spin-orbit torque (SOT) [2], [3], [4]. STT drives current directly through the tunnel barrier, whereas SOT generally uses a separate current path and requires symmetry breaking for deterministic perpendicular switching [5]. Voltage control of magnetic states, rather than sustained current flow, offers an alternative route to reducing or eliminating the need for spin-torque writing currents.

Voltage-controlled magnetic anisotropy (VCMA) modulates perpendicular magnetic anisotropy (PMA) through the electric-field response of ferromagnet/oxide interfaces [6], [7]. Researchers have used this effect to induce magnetization reversal with voltage pulses [8], [9]. However, in conventional precessional switching schemes, the final magnetic state depends on the magnetization precession trajectory and precise sub-nanosecond pulse termination [9], [10]. Bidirectional voltage-driven switching without an applied magnetic field remains challenging in practice.

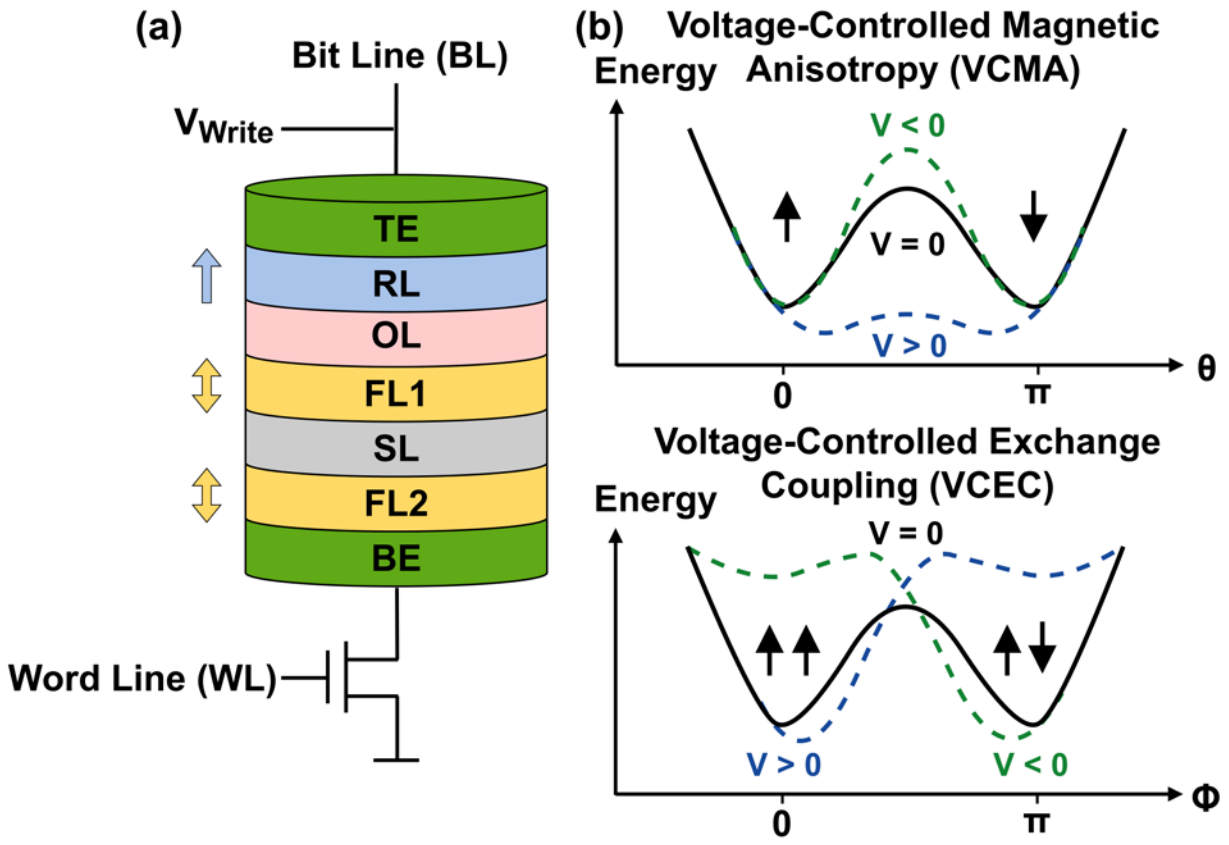

Fig. 1. SAF-MTJ structure and voltage-control mechanisms. (a) Device stack containing the reference layer (RL), oxide layer (OL), free layers (FL1/FL2), and spacer layer (SL). TE/BE denote the top/bottom electrodes and BL/WL denote the bit/word lines. (b) Schematic energy profiles: positive bias (blue) lowers the FL1 anisotropy and favors parallel layer alignment; negative bias (green) raises the anisotropy and favors antiparallel alignment.

Synthetic antiferromagnets (SAFs) couple two ferromagnetic layers through Ruderman-Kittel-Kasuya-Yosida (RKKY) interlayer exchange coupling (IEC) [11]. Electric-field control of the preferred interlayer alignment has been demonstrated through ionic-liquid gating [12], and recent work has also realized static VCMA-driven switching in artificial antiferromagnetic multilayers [13]. At the device level, voltage-controlled exchange coupling (VCEC) enables bipolar switching of one magnetic sublayer while the other retains its magnetization direction in perpendicular SAF-MTJs [14], and compact modeling highlights the potential of VCEC for low-power operation [15]. Furthermore, ultrafast unidirectional switching driven by combined VCMA and VCEC has been investigated under a static field [16].

In this letter, we develop a micromagnetic model of a dual-free-layer SAF-MTJ governed by cooperative VCMA and VCEC, without an applied magnetic field or STT/SOT driving terms. A bipolar sequence reverses the two free layers in two stages, thereby complementing the stored state; we define this process as Tic-Toc switching.

## II. MICROMAGNETIC SIMULATION AND TIC-TOC SWITCHING

The spintronic memory cell, which combines VCMA and VCEC, is shown in Fig. 1(a). The reference layer (RL), oxide layer (OL), and first free layer (FL1) form a conventional MTJ for data readout. FL1 and the second free layer (FL2) form the SAF through a nonmagnetic spacer layer (SL).

The baseline geometry consists of two circular free layers,

TABLE I
SIMULATION PARAMETERS

| Parameter | Description | Value |
| --- | --- | --- |
| $D$ | Diameter | 50 nm |
| $t_{f1,2}$ | FL1/FL2 thickness | 1 nm |
| $t_{ox}$ | Oxide layer thickness | 1 nm |
| $M_{s1,2}$ | FL1/FL2 saturation magnetization | $625 \times 10^3$ A/m |
| $A_{ex1,2}$ | FL1/FL2 intralayer exchange stiffness | 15 pJ/m |
| $K_{u1,2}$ | FL1/FL2 anisotropy coefficient | $5 \times 10^5$ J/m$^3$ |
| $J_{ex}$ | IEC energy density | $-1 \times 10^{-4}$ J/m$^2$ |
| $\xi_{VCMA}$ | VCMA coefficient | 80 fJ/(V·m) |
| $\xi_{VCEC}$ | VCEC coefficient | 200 fJ/(V·m) |
| $\alpha$ | Gilbert damping factor | 0.1 |

each 50 nm in diameter and 1 nm thick, discretized into 1 nm × 1 nm × 1 nm cells. The two layers have identical saturation magnetization, intralayer exchange stiffness, and Gilbert damping parameters. The magnetization dynamics are simulated using MuMax3 [17]. Parameter definitions and zero-bias values, selected with reference to values widely used in micromagnetic simulations, are listed in Table I [18], [19], [20].

VCMA and VCEC are modeled as linear voltage-induced modulations of FL1’s uniaxial perpendicular anisotropy constant $K_u(V)$ and the IEC energy per unit area $J_{ex}(V)$ [15]:

$$K_u(V) = K_u(0) - \xi_{VCMA} \frac{V}{t_{f1} t_{ox}} \tag{1}$$

$$J_{ex}(V) = J_{ex}(0) + \xi_{VCEC} \frac{V}{t_{ox}} \tag{2}$$

Here, $t_{f1}$ and $t_{ox}$ are the FL1 and oxide thicknesses, respectively. $\xi_{VCMA}$ and $\xi_{VCEC}$ are the VCMA and VCEC coefficients. Positive $J_{ex}$ favors parallel alignment, whereas negative $J_{ex}$ favors antiparallel alignment. VCMA primarily modifies the PMA energy barrier of FL1, whereas VCEC changes the exchange coupling strength and preferred alignment between the two SAF free layers. These effects are illustrated in Fig. 1(b).

The local unit magnetization $\vec{m}_i$ obeys the Landau-Lifshitz-Gilbert (LLG) equation [21]:

$$\frac{d\vec{m}_i}{dt} = -\gamma_0 \left( \vec{m}_i \times \vec{H}_{eff,i} \right) + \alpha_i \left( \vec{m}_i \times \frac{d\vec{m}_i}{dt} \right) \tag{3}$$

where $\gamma_0$ is the gyromagnetic coefficient and $\alpha_i$ is the dimensionless Gilbert damping parameter.

The model excludes STT/SOT driving terms and an applied magnetic field. The effective field comprises contributions from magnetic anisotropy, intralayer exchange, IEC and demagnetization. For the two layers, the effective fields are given by

$$\vec{H}_{eff,1} = \vec{H}_{ani,1}(V) + \vec{H}_{ex,1} + \vec{H}_{IEC,1}(V) + \vec{H}_{demag,1} \tag{4}$$

$$\vec{H}_{eff,2} = \vec{H}_{ani,2} + \vec{H}_{ex,2} + \vec{H}_{IEC,2}(V) + \vec{H}_{demag,2} \tag{5}$$

where $\vec{H}_{ani,i} = \frac{2K_{u,i}}{\mu_0 M_{s,i}} \left( \vec{m}_i \cdot \vec{e}_i \right) \vec{e}_i$, $\vec{H}_{ex,i} = \frac{2A_{ex,i}}{\mu_0 M_{s,i}} \nabla^2 \vec{m}_i$, $\vec{H}_{IEC,i}(V) = \frac{J_{ex}(V)}{\mu_0 M_{s,i} t_{f,i}} \vec{m}_j$, $\vec{H}_{demag,i} = -M_{s,i} \vec{m}_i \cdot \vec{N}$. $\vec{m}_i$ is the normalized magnetization, and $\vec{e}_i$ is the unit vector along the anisotropy easy axis. $\vec{N}$ is the dimensionless demagnetizing tensor determined by the geometry.

Fig. 2(a) illustrates the voltage-induced modulation of the anisotropy and IEC energy profiles during Tic-Toc switching. +1.55 V Tic combines a reduced FL1 anisotropy barrier with ferromagnetic (FM) coupling (“release”), whereas -1.55 V Toc combines an increased FL1 barrier with stronger antiferromagnetic (AFM) coupling (“lock”). As shown in Fig. 2(b), the same pulse sequence enables bidirectional switching between the two antiparallel states.

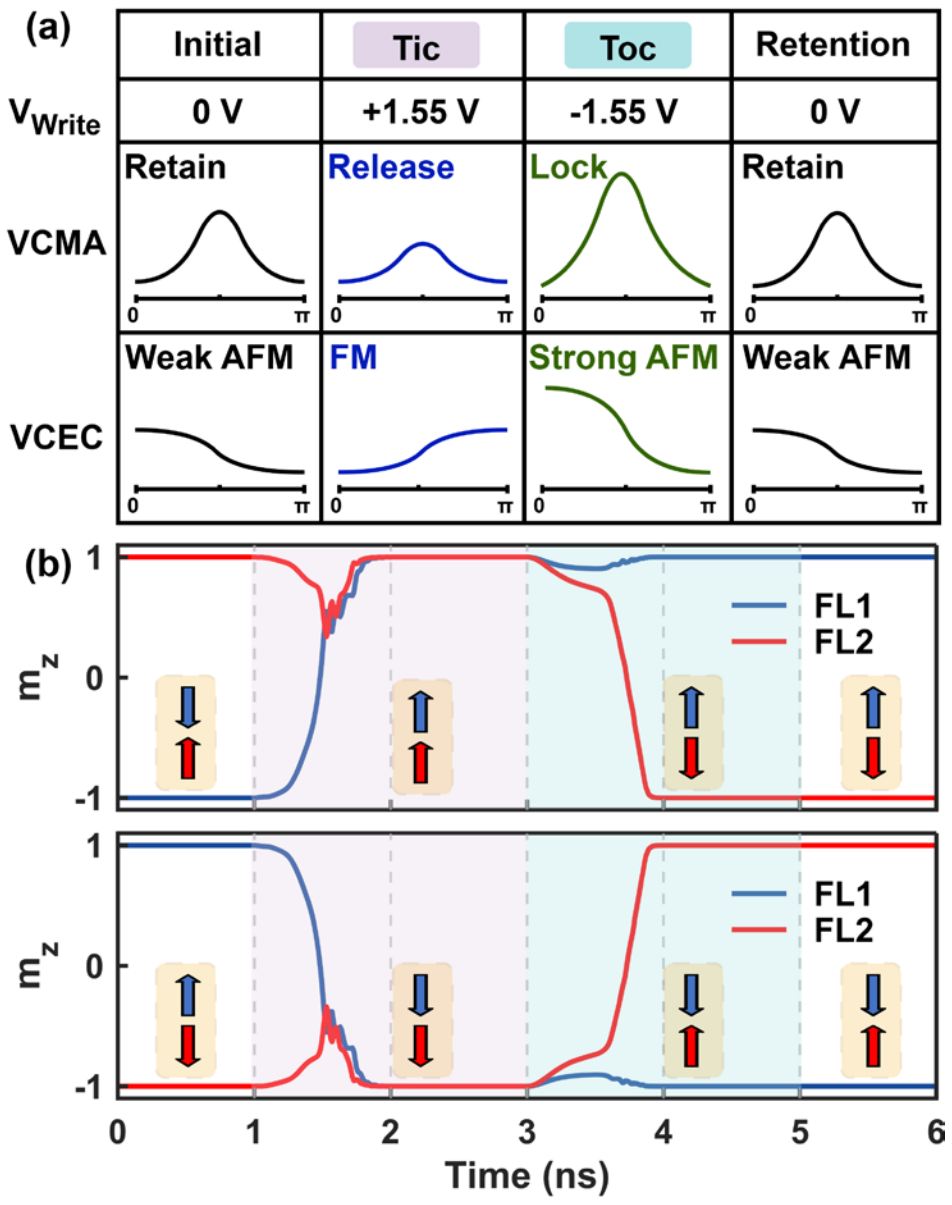

Fig. 2. Sequential Tic-Toc switching. (a) VCMA and VCEC energy profiles throughout the switching cycle. (b) Simulated magnetization dynamics of the normalized out-of-plane magnetization of FL1 (blue) and FL2 (red) under successive +1.55 V Tic (purple) and -1.55 V Toc (cyan) pulses for both initial antiparallel states.

During the positive pulse, VCMA lowers the PMA of FL1, while VCEC changes the IEC from AFM to FM. The reduced FL1 barrier allows FL1 to reverse under the FM exchange coupling, while FL2 retains its initial magnetization polarity. Therefore, FL1 aligns with FL2, and the system relaxes toward the parallel intermediate state. This completes the Tic stage, with the orientation of FL2 determining the alignment adopted by FL1.

During the negative pulse, VCMA increases the PMA of FL1 above its zero-bias value, stabilizing the orientation established during Tic. Meanwhile, VCEC restores and strengthens the AFM coupling, favoring antiparallel alignment. The IEC field acting on FL2 now points opposite to the newly written FL1 magnetization. With FL1 stabilized by its increased anisotropy and FL2 retaining its unchanged anisotropy, the coupled dynamics drive FL2 reversal while preserving the polarity of FL1. The system consequently reaches the antiparallel state, completing the Toc stage. Antiparallel order is thereby restored, with both free-layer magnetizations reversed relative to their initial orientations.

VCMA controls the reversal barrier of FL1, while VCEC switches the preferred interlayer alignment between the two stages. After voltage removal, the anisotropy and IEC return to their zero-bias values, and the final antiparallel state persists stably.

# III. DISCUSSION

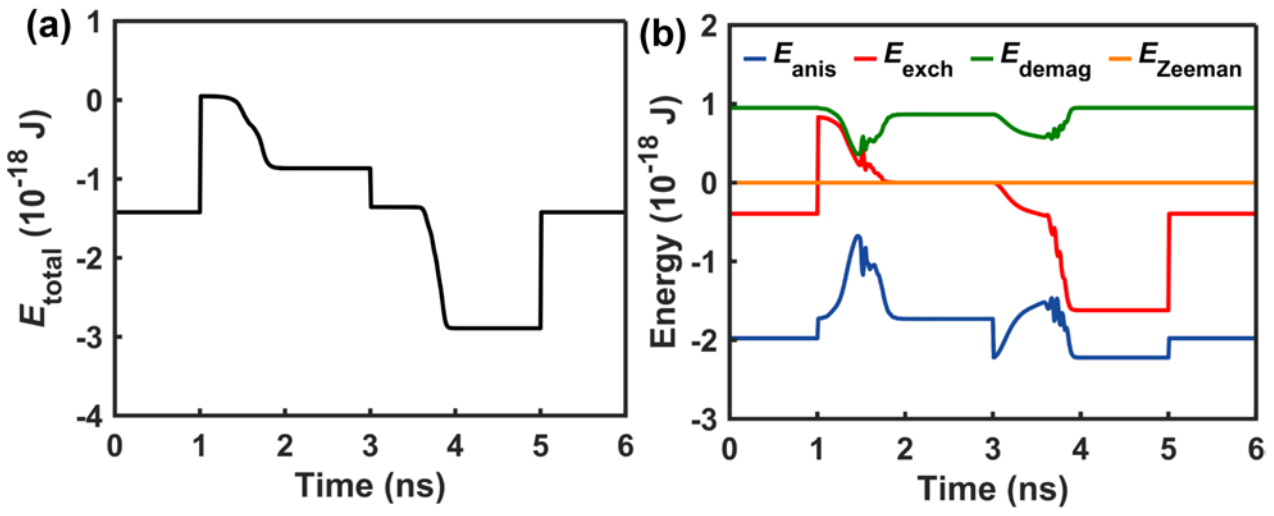

Fig. 3. Simulated magnetic energy during the bipolar Tic-Toc switching sequence. (a) Total magnetic energy ($E_{total}$) and (b) anisotropy ($E_{anis}$), exchange ($E_{exch}$), demagnetization ($E_{demag}$), and Zeeman ($E_{Zeeman}$) contributions.

To elucidate the energetic pathway of Tic-Toc switching, Fig. 3 resolves the total magnetic energy into anisotropy, exchange, demagnetizing, and Zeeman contributions. The Zeeman contribution is zero because we apply no external magnetic field. The total magnetic energy is expressed as

$$E_{total} = E_{anis} + E_{exch} + E_{demag} + E_{Zeeman} \quad (6)$$

Fig. 3(a) shows the total magnetic energy during the bipolar pulse sequence. The total energy changes at the voltage steps and relaxes during each pulse. After voltage removal, it returns to its initial zero-bias level, although both free-layer magnetizations have reversed. This equality is consistent with the energetic degeneracy of the two opposite antiparallel states at zero bias.

Fig. 3(b) resolves the individual energy contributions. The anisotropy and exchange energies vary markedly during both switching stages and are the principal contributions governing the magnetic configuration. These variations are consistent with the two-stage switching mechanism driven by cooperative VCMA and VCEC.

Moreover, the relaxation plateaus suggest reduced sensitivity to precise pulse termination. Conventional precessional VCMA switching depends on the precession phase at voltage removal [9], [10]. Here, the selected pulses allow relaxation toward the intermediate and final configurations.

Table II provides a representative comparison with STT-MTJ and SOT-MTJ characteristics. In the simulations, the applied bipolar pulse sequence lasted about 4 ns, within the typical nanosecond range for STT-MTJ but longer than for high-speed SOT-MTJ. Although read and write operations share the same path, the model predicts that a negative read bias enhances the PMA of FL1 and strengthens AFM coupling. This may help stabilize the stored antiparallel state during readout and reduce the risk of read-induced disturbance.

Practical implementation depends on the material response and electrical operating conditions. The present model assumes linear voltage responses for VCMA and VCEC and solves only the magnetization dynamics of the two free layers. The signs and magnitudes of the two modulation coefficients, as well as the feasibility of realizing them simultaneously, require further experimental investigation and validation in the same device. These findings may guide future experimental studies and contribute to design and experimental realization of low-power spintronic memories.

TABLE II
COMPARISON OF DIFFERENT MEMORIES

| Characteristics | STT-MTJ | SOT-MTJ | VCMA-VCEC-MTJ |
| --- | --- | --- | --- |
| Mechanism | STT | SOT | VCMA+VCEC |
| Write excitation | Spin-polarized current | In-plane current | Voltage |
| Read/Write disturbance | Yes | No | No |
| Field-free | Yes | No | Yes |
| Write-pulse duration | ~1-10 ns | ~0.2-1 ns | ~4 ns |

The STT and SOT columns refer to conventional two-terminal and three-terminal perpendicular MTJs [5], [22], [23].

# IV. CONCLUSION

We present a sequential magnetization-switching mechanism in a SAF-MTJ based on the cooperative action of VCMA and VCEC. Staged modulation of the anisotropy barrier and interlayer exchange coupling enables Tic-Toc switching without an applied magnetic field or STT/SOT driving terms. Coordinated control of magnetic anisotropy and interlayer exchange coupling thus offers a potential route to voltage-driven nonvolatile spintronic devices. These findings provide a theoretical basis for further SAF-MTJ design and experimental validation.

# REFERENCES

[1] S. Bhatti, R. Sbiaa, A. Hirohata, H. Ohno, S. Fukami, and S. N. Piramanayagam, "Spintronics based random access memory: a review," *Mater. Today,* vol. 20, no. 9, pp. 530-548, Nov. 2017, doi: 10.1016/j.mattod.2017.07.007.

[2] J. C. Slonczewski, "Current-driven excitation of magnetic multilayers," *J. Magn. Magn. Mater.,* vol. 159, no. 1-2, pp. L1-L7, Jun. 1996, doi: 10.1016/0304-8853(96)00062-5.

[3] W. Cai, K. Shi, Y. Zhuo, D. Zhu, Y. Huang, J. Yin, K. Cao, Z. Wang, Z. Guo, Z. Wang, G. Wang, and W. Zhao, "Sub-ns Field-Free Switching in Perpendicular Magnetic Tunnel Junctions by the Interplay of Spin Transfer and Orbit Torques," *IEEE Electron Device Lett.,* vol. 42, no. 5, pp. 704-707, May 2021, doi: 10.1109/LED.2021.3069391.

[4] A. Manchon, J. Železný, I. M. Miron, T. Jungwirth, J. Sinova, A. Thiaville, K. Garello, and P. Gambardella, "Current-induced spin-orbit torques in ferromagnetic and antiferromagnetic systems," *Rev. Mod. Phys.,* vol. 91, no. 3, Sep. 2019, Art. no. 035004, doi: 10.1103/RevModPhys.91.035004.

[5] V. D. Nguyen, S. Rao, K. Wostyn, and S. Couet, "Recent progress in spin-orbit torque magnetic random-access memory," *npj Spintron.,* vol. 2, no. 1, Oct. 2024, Art. no. 48, doi: 10.1038/s44306-024-00044-1.

[6] T. Maruyama, Y. Shiota, T. Nozaki, K. Ohta, N. Toda, M. Mizuguchi, A. A. Tulapurkar, T. Shinjo, M. Shiraishi, S. Mizukami, Y. Ando, and Y. Suzuki, "Large voltage-induced magnetic anisotropy change in a few atomic layers of iron," *Nat. Nanotechnol.,* vol. 4, no. 3, pp. 158-161, Mar. 2009, doi: 10.1038/nnano.2008.406.

[7] J. G. Athas, C. Duffee, T. Neuner, N. D. Melendez, J. A. Katine, and P. Khalili Amiri, "Statistical Study of Large Voltage-Controlled Magnetic Anisotropy in 3X-nm Perpendicular Magnetic Tunnel Junctions," *IEEE Electron Device Lett.,* vol. 46, no. 9, pp. 1549-1552, Sep. 2025, doi: 10.1109/LED.2025.3589956.

[8] Y. Shiota, T. Nozaki, F. Bonell, S. Murakami, T. Shinjo, and Y. Suzuki, "Induction of coherent magnetization switching in a few atomic layers of FeCo using voltage pulses," *Nat. Mater.,* vol. 11, no. 1, pp. 39-43, Jan. 2012, doi: 10.1038/nmat3172.

[9] S. Kanai, M. Yamanouchi, S. Ikeda, Y. Nakatani, F. Matsukura, and H. Ohno, "Electric field-induced magnetization reversal in a perpendicular-anisotropy CoFeB-MgO magnetic tunnel junction," *Appl. Phys. Lett.,* vol. 101, no. 12, Sep. 2012, Art. no. 122403, doi: 10.1063/1.4753816.

[10] Y. Shao, V. Lopez-Dominguez, N. Davila, Q. Sun, N. Kioussis, J. A. Katine, and P. Khalili Amiri, "Sub-volt switching of nanoscale voltage-

controlled perpendicular magnetic tunnel junctions," *Commun. Mater.,* vol. 3, no. 1, Nov. 2022, Art. no. 87, doi: 10.1038/s43246-022-00310-x.

[11] D. Lyu, D. Zhang, D. B. Gopman, Y. Lv, O. J. Benally, and J.-P. Wang, "Ferromagnetic resonance and magnetization switching characteristics of perpendicular magnetic tunnel junctions with synthetic antiferromagnetic free layers," *Appl. Phys. Lett.,* vol. 120, no. 1, Jan. 2022, Art. no. 012404, doi: 10.1063/5.0075043.

[12] Q. Yang, L. Wang, Z. Zhou, L. Wang, Y. Zhang, S. Zhao, G. Dong, Y. Cheng, T. Min, Z. Hu, W. Chen, K. Xia, and M. Liu, "Ionic liquid gating control of RKKY interaction in FeCoB/Ru/FeCoB and $(Pt/Co)_2/Ru/(Co/Pt)_2$ multilayers," *Nat. Commun.,* vol. 9, no. 1, Mar. 2018, Art. no. 991, doi: 10.1038/s41467-018-03356-z.

[13] H. Nakayama, T. Nozaki, T. Yamaji, T. Nozaki, H. Imamura, and S. Yuasa, "Static magnetization switching in an artificial antiferromagnetic multilayer driven by a voltage-controlled magnetic anisotropy effect," *Nat. Mater.,* vol. 25, no. 10, pp. 1762-1768, Oct. 2026, doi: 10.1038/s41563-026-02575-w.

[14] D. Zhang, M. Bapna, W. Jiang, D. Sousa, Y.-C. Liao, Z. Zhao, Y. Lv, P. Sahu, D. Lyu, A. Naeemi, T. Low, S. A. Majetich, and J.-P. Wang, "Bipolar Electric-Field Switching of Perpendicular Magnetic Tunnel Junctions through Voltage-Controlled Exchange Coupling," *Nano Lett.,* vol. 22, no. 2, pp. 622-629, Jan. 2022, doi: 10.1021/acs.nanolett.1c03395.

[15] Z. Tong, X. Wang, X. Wu, Y. Zhang, and Q. Shao, "Modeling of Magnetic Tunnel Junction Switching by Voltage-Controlled Exchange Coupling," *IEEE Electron Device Lett.,* vol. 45, no. 8, pp. 1449-1452, Aug. 2024, doi: 10.1109/LED.2024.3411660.

[16] Q. Jia, Y.-C. Chen, Y. Lv, D. Zhang, S. Liang, Y. Yang, and J.-P. Wang, "Ultrafast voltage-induced switching enabled by coupling dynamics in perpendicular magnetic tunnel junction," *Appl. Phys. Lett.,* vol. 127, no. 26, Dec. 2025, Art. no. 262407, doi: 10.1063/5.0302502.

[17] A. Vansteenkiste, J. Leliaert, M. Dvornik, M. Helsen, F. Garcia-Sanchez, and B. Van Waeyenberge, "The design and verification of MuMax3," *AIP Adv.,* vol. 4, no. 10, Oct. 2014, Art. no. 107133, doi: 10.1063/1.4899186.

[18] R. Zhou, H. Zhang, J. He, Q. Huang, H. Wang, and S. Chang, "Multilayer Field-Free Magnetic Tunnel Junction With Interlayer Dzyaloshinsky–Moriya Interaction," *IEEE Trans. Magn.,* vol. 62, no. 2, Feb. 2026, Art. no. 3400106, doi: 10.1109/TMAG.2025.3645739.

[19] M. Hoffmann, V. Krizakova, V. Kateel, K. Cai, S. Couet, and P. Gambardella, "Pulse-shaping strategies for efficient switching of magnetic tunnel junctions by spin-orbit torque," *Phys. Rev. Appl.,* vol. 22, no. 3, Sep. 2024, Art. no. 034052, doi: 10.1103/PhysRevApplied.22.034052.

[20] S. Sin and S. Oh, "Lateral double magnetic tunnel junction device with orthogonal polarizer for high-performance magnetoresistive memory," *Sci. Rep.,* vol. 12, no. 1, Nov. 2022, Art. no. 19762, doi: 10.1038/s41598-022-24075-y.

[21] T. L. Gilbert, "A phenomenological theory of damping in ferromagnetic materials," *IEEE Trans. Magn.,* vol. 40, no. 6, pp. 3443-3449, Nov. 2004, doi: 10.1109/TMAG.2004.836740.

[22] G. Di Pendina, K. Jabeur, P. Vanhauwaert, G. D. Pendina, F. Oboril, R. Bishnoi, M. Ebrahimi, N. Lamard, O. Boulle, K. Garello, J. Langer, B. Ocker, M.-C. Cyrille, P. Gambardella, M. Tahoori, and G. Gaudin, "Ultra-Fast and High-Reliability SOT-MRAM: From Cache Replacement to Normally-Off Computing," *IEEE Trans. Multi-Scale Comput. Syst.,* vol. 2, no. 1, pp. 49-60, Jan.–Mar. 2016, doi: 10.1109/TMSCS.2015.2509963.

[23] K. Garello, F. Yasin, S. Couet, L. Souriau, J. Swerts, S. Rao, S. V. Beek, W. Kim, E. Liu, S. Kundu, D. Tsvetanova, K. Croes, N. Jossart, E. Grimaldi, M. Baumgartner, D. Crotti, A. Fumémont, P. Gambardella, and G. S. Kar, "SOT-MRAM 300MM Integration for Low Power and Ultrafast Embedded Memories," in *Proc. IEEE Symp. VLSI Circuits*, Honolulu, HI, USA, Jun. 2018, pp. 81-82, doi: 10.1109/VLSIC.2018.8502269.